# Mechanical tension and conformational switching jointly govern programmed -1 ribosomal frameshifting

Qiangzeng Huang[1,2], Gang Chen[3,4,5], Chi Xiong[*1,2]

[1]College of Physics and Electric Information Engineering, Minjiang University, Fuzhou, 350108, China
[2]Minjiang Collaborative Center for Theoretical Physics, Minjiang University, Fuzhou, 350108, China
[3]School of Medicine, The Chinese University of Hong Kong, Shenzhen (CUHK-Shenzhen), Shenzhen, 518172, China;
[4]Guangdong Basic Research Center of Excellence for Aggregate Science, School of Science and Engineering, The Chinese University of Hong Kong, Shenzhen (CUHK-Shenzhen), Shenzhen 518172, Guangdong, P.R. China;
[5]The Chinese University of Hong Kong, Shenzhen (CUHK-Shenzhen) Futian Biomedical Innovation R&D Center, Shenzhen 518031, Guangdong, P.R. China.

**ABSTRACT**. Programmed -1 ribosomal frameshifting is a translational recoding event whose efficiency varies widely across viral mRNA structures and remains incompletely understood. Single-molecule measurements reveal a fundamental paradox: the unfolding force of the downstream RNA structure correlates with frameshifting efficiency in some systems, but not in others. We resolve this paradox using a stochastic kinetic theory that couples the conformational switching of the mRNA with the force-dependent translocation of the ribosome. A closed-form expression for the frameshifting probability is derived as a product of three factors, $P_{\text{shift}} = R/(1 + K)/[1 + e^{(F_c - F)/F_b}$, a force-dependent term, the conformational equilibrium constant $K$, and a dimensionless kinetic factor R, showing that the macroscopic efficiency is determined not by the force in isolation, but by their interplay. Strikingly, this framework collapses previously incompatible experimental datasets onto a universal curve.

## I. INTRODUCTION.

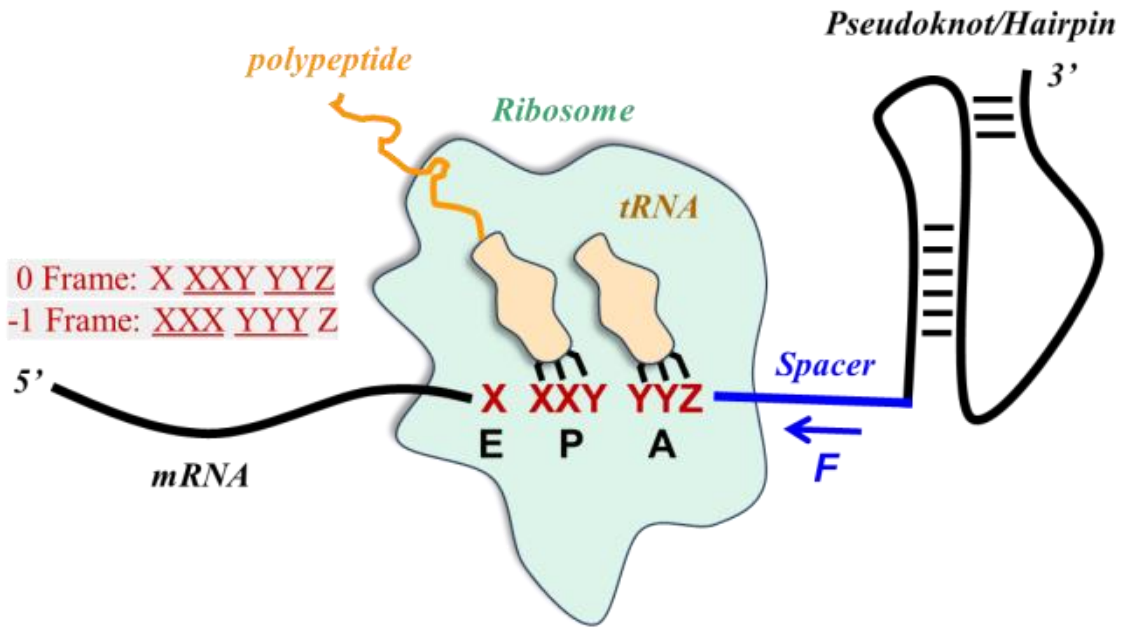

FIG 1. Minimal mechanical setup of programmed -1 ribosomal frameshifting (-1 PRF). A ribosome translates the mRNA in the 5’→3’ direction, with the slippery sequence X_XXY_YYZ (red) positioned across the exit (E), peptidyl (P), and aminoacyl (A) sites and the P- and A-site tRNAs paired to the XXY and YYZ codons in the 0 frame. A single-stranded spacer (blue) connects the ribosome to a downstream stimulatory structure—a pseudoknot or hairpin. As the ribosome translocates toward this structure, it loads the spacer with a tension $F$ that stalls the ribosome; the resulting destabilization of the codon–anticodon pairing lets the tRNAs slip backward by one nucleotide and re-pair in the -1 frame, XXX_YYY_Z, shifting the reading frame from 0 to -1.

How does a macromolecular machine, such as ribosomes, convert mechanical force and stochastic fluctuations into a functional event with a fixed, reproducible probability? A clean setting for this nonequilibrium problem is programmed -1 ribosomal frameshifting (-1 PRF): while translocating along an mRNA, the ribosome occasionally slips backward by one nucleotide and resumes translation in a new reading frame. Many viruses, including HIV-1 and SARS-CoV-2, rely on -1 PRF to fix the ratio of their replication proteins [1-4]. This ratio is set by the frameshifting efficiency—the probability that a ribosome executes the -1 slip—and is critical for viral replication: even minor deviations severely impair infectivity [5-7], making -1 PRF a prominent antiviral target. Nevertheless, a unified quantitative framework for predicting this efficiency remains lacking. Can such a framework be constructed as a general physics model, without relying on virus-specific or biochemical details? Here we propose such a framework, based solely on biomechanical forces and stochastic kinetics.

The minimal mechanical setting for -1 PRF is shown in Fig. 1 [1, 2]: a slippery sequence at the ribosomal A and P sites, a stable downstream structure (typically a pseudoknot or hairpin), and a single-stranded spacer of a few nucleotides connecting them. As the ribosome translocates against the downstream structure, it builds up a tension $F$ in the spacer that drives partial unfolding of the downstream structure and transiently stalls the ribosome. Under this tension, codon–anticodon pairing at the slippery site is destabilized, permitting a backward slip into the -1 frame. The spacer tension $F$ thus couples translocation, mRNA unfolding, and frameshifting, and emerges as the natural control parameter of the process [8,9].

The mechanical picture thus suggests that the frameshifting efficiency is governed by the spacer tension $F$ [9-11]. Following this idea, Cao and Chen developed a free-energy-landscape model for the spacer and downstream structure, predicting a simple exponential relation between $F$ and efficiency [11]. Consistently, single-molecule experiments by Chen et al. found that the pseudoknot unfolding force correlates with efficiency across a series of mutants, providing strong support for this mechanical perspective [12].

However, this purely mechanical picture fails when comparing across structures: among nine structurally distinct pseudoknots with efficiencies of 2%–30%, Ritchie et al. found no correlation with average unfolding force, unfolding rate, or energy-landscape parameters [13]. Instead, they pointed to a different physical origin: what matters is not the static strength of the barrier, but the ability of the downstream structure to change shape—its conformational dynamics. Halma et al. recently reinforced this view by showing that the conformational heterogeneity of the stimulatory structure, captured by a Shannon entropy $H$, correlates with frameshifting efficiency [14].

Further support for this dynamical view comes from live-cell experiments. Lyon et al. observed that only a minor subpopulation of mRNAs (~8%) in a cell actually support frameshifting [15]. This heterogeneity cannot be explained by a static mechanical barrier: since all these mRNAs are identical in sequence, a purely mechanical model would predict the same frameshifting probability for each mRNAs. Instead, it implies that the mRNA switches stochastically between multiple different conformations which we classify them into two functional states. Since the exact microscopic structural geometry of these conformations remains elusive, we define them purely by their kinetic functions: a non-frameshifting state (state 0), in which the ribosome can only undergo normal passage, and a frameshifting-competent state (state 1), in which the ribosome at the slippery site has a finite probability of executing a -1 PRF. This switching dynamics is a key factor in determining the overall frameshifting probability.

The apparent contradictions among existing experimental data, together with these newly observed dynamics, raise a set of crucial questions. The spacer force alone is clearly insufficient to account for frameshifting efficiency. What role, then, does the mRNA's conformational switching play? Moreover, because this switching is spontaneous, the finite dwell time of the ribosome at the frameshift site becomes a critical variable [16-18]. This dwell time is strongly state-dependent and can be prolonged by an order of magnitude upon the ribosome’ stalling (e.g., from ~13 s to ~138 s in the dnaX system [16]). Does the mRNA switch conformation during this extended pause, thereby dynamically modifying the frameshifting probability? Can force, conformational switching, and dwell time be unified into a single quantitative framework?

To resolve these questions, we explicitly couple the spontaneous conformational switching of the mRNA with the force-dependent translocation kinetics of the ribosome. From the master equations governing this coupled stochastic process, we derive a exact closed-form expression for the global frameshifting probability. The predictions are validated by Monte Carlo simulations and a broad range of experimental data, providing a unified quantitative description for -1 PRF.

## II. MODEL AND METHODS

### A. mRNA conformational dynamics

We model the mRNA as a two-state stochastic system, switching between a non-frameshifting state (state 0) and a frameshifting-competent state (state 1). The inner-state transition kinetics are governed by the rates $k_{\mathrm{b}}$ (0→1) and $k_{\mathrm{f}}$ (1→0). The time evolution of the probabilities $p_0(t)$ and $p_1(t)$ for the mRNA to reside in each state follows the two-state master equation:

$$\frac{d}{dt}\begin{pmatrix} p_0(t) \\ p_1(t) \end{pmatrix} = \begin{pmatrix} -k_{\mathrm{b}} & k_{\mathrm{f}} \\ k_{\mathrm{b}} & -k_{\mathrm{f}} \end{pmatrix}\begin{pmatrix} p_0(t) \\ p_1(t) \end{pmatrix} \tag{1}$$

whose steady-state solution gives:

$$\pi_0 = k_{\mathrm{f}} / \left(k_{\mathrm{b}} + k_{\mathrm{f}}\right), \quad \pi_1 = k_{\mathrm{b}} / \left(k_{\mathrm{b}} + k_{\mathrm{f}}\right) \tag{2}$$

The thermodynamic equilibrium constant characterizing the state switching is defined as:

$$K \equiv k_{\mathrm{f}} / k_{\mathrm{b}} = \tau_0 / \tau_1 \tag{3}$$

where $\tau_0 = 1/k_{\mathrm{b}}$ and $\tau_1 = 1/k_{\mathrm{f}}$ are the mean residence times of the mRNA in state 0 and 1, respectively. To explicitly capture the spatiotemporal coupling between ribosome translocation and mRNA conformational switching, we discretize the mRNA into $L$ segments (codons) and formulate the master equation in a compact matrix form (see SI Sec. S1 for details):

$$\frac{d}{dt}\begin{pmatrix} \mathbf{P}_0(t) \\ \mathbf{P}_1(t) \end{pmatrix} = \left[\begin{pmatrix} \mathbf{M}_0 & 0 \\ 0 & \mathbf{M}_1 \end{pmatrix} + \begin{pmatrix} -k_{\mathrm{b}} & k_{\mathrm{f}} \\ k_{\mathrm{b}} & -k_{\mathrm{f}} \end{pmatrix} \otimes \mathbf{I}\right]\begin{pmatrix} \mathbf{P}_0(t) \\ \mathbf{P}_1(t) \end{pmatrix} \tag{4}$$

Here, $\mathbf{P}_s(t)$ ($s = 0, 1$) represents the probability vector of the ribosome being at any of the $L$ segments while the mRNA is in state-s. The matrices $\mathbf{M}_0$ and $\mathbf{M}_1$ describe the biased random walk of the ribosome along the mRNA in the respective states, incorporating the site-specific exit rates at the frameshift site $N$. The off-diagonal terms $k_b$ and $k_f$ represent the mRNA conformational switching, which is coupled to the ribosome position through the identity matrix $\mathbf{I}$.

## B. Ribosomes kinetics and -1 frameshifting

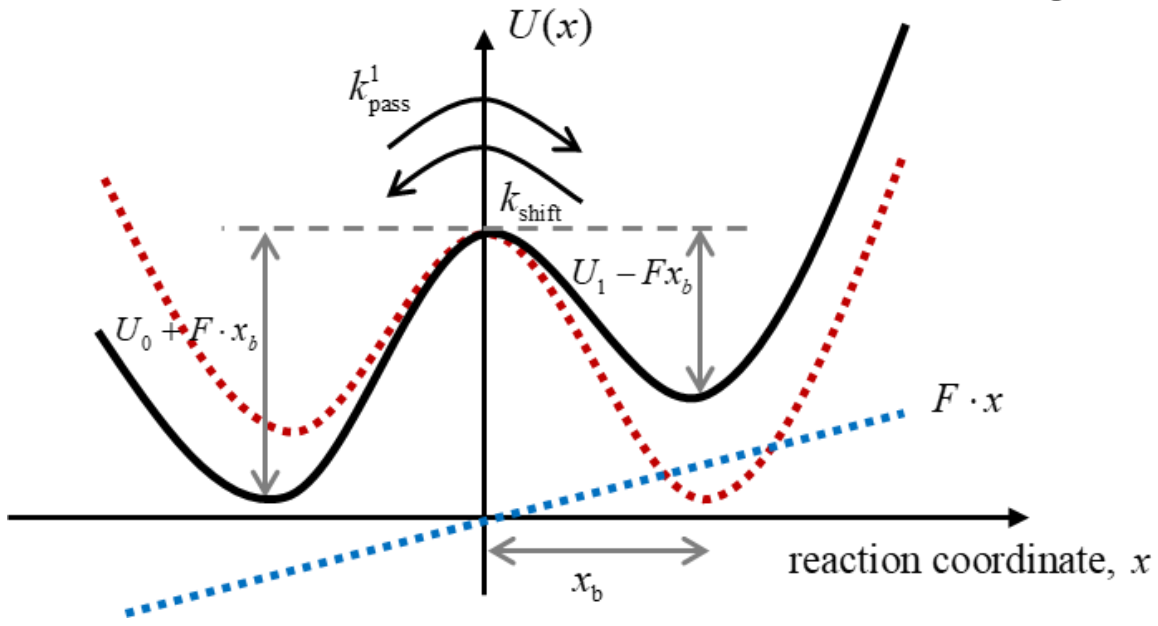

FIG 2. Schematic of the energy landscape at the slippery site under spacer tension $F$. The total energy landscape $U(x)$ (black solid curve) results from the intrinsic landscape (red dashed curve) tilted by the mechanical work of the force $F$ (blue dashed line). The tilt lowers the slippage barrier from its intrinsic value $U_1$ to $U_1 - Fx_b$ while raising the barrier for normal passage from $U_0$ to $U_0 + Fx_b$.

When the mRNA is in state 0, the ribosome can only pass normally with rate $k^0_{pass}$, consistent with the experimental observation that -1 frameshifting occurs exclusively in the frameshifting-competent state [15].

When in state 1, the ribosome applies a mechanical force $F$ through the spacer, tilting the energy landscape at the slippery site (Fig. 2). This force lowers the barrier for -1 frameshifting from $U_1$ to $U_1 - Fx_b$, and raising the barrier for normal passage $U_0$ to $U_0 + Fx_b$, where $x_b$ is the characteristic length scale of the transition coordinate [11]. According to Kramer rate theory [19], the competing exit pathways in state 1 have rates:

$$k^1_{\text{pass}} = k_0 e^{-(U_0 + Fx_b)/k_B T}, \quad k_{\text{shift}} = k_0 e^{-(U_1 - Fx_b)/k_B T} \quad \text{(5a)}$$

Here $k^1_{pass}$ denotes the rate of normal passage, and $k_{\text{shift}}$ denotes the rate of -1 frameshifting. In state 0, the normal passage rate is:

$$k^0_{\text{pass}} = k_0 e^{-U_0/k_B T} = k^1_{\text{pass}} |_{F=0} \quad \text{(5b)}$$

where $k_0$ is a rate constant, and $U_0$, $U_1$ are the intrinsic zero-force barrier heights.

These force-dependent rates determine the mean dwell times of ribosome at the frameshifting site in each state:

$$\tau^0_{\text{pass}} = 1/k^0_{\text{pass}}, \quad \tau^1_{\text{pass}} = 1/\left(k^1_{\text{pass}} + k_{\text{shift}}\right) \quad \text{(6)}$$

Importantly, $U_0$ and $U_1$ represent the effective activation barriers that the ribosome must overcome for normal passage and -1 slippage, respectively. They are distinct from the macroscopic unfolding barrier of the downstream structure. The difference $U_1 - U_0$ reflects the relative thermodynamic stability of the two reading frames, strongly supported by the observation that mutating the slippery sequence abolishes -1 frameshifting almost entirely [15].

The spacer tension $F$, on the other hand, characterizes the mechanical resistance of the downstream structure. It is generated when the translocating ribosome is blocked by the folded downstream structure at the frameshift site. This mechanical force plays two distinct roles: it tilts the local energy landscape at the slippery site, and it drives the partial unfolding of the downstream structure.

The conditional frameshifting probability in state 1 is therefore:

$$\phi_1(F) = \frac{k_{\text{shift}}}{k^1_{\text{pass}} + k_{\text{shift}}} = \frac{1}{1 + \mathrm{e}^{(F_c - F)/F_b}} \quad \text{(7)}$$

where $F_b \equiv k_B T/2x_b$ is the thermal force scale, and

$$F_t \equiv \left(U_1 - U_0\right)/2x_b \quad \text{(8)}$$

is the critical tension, which is determined purely by the intrinsic barrier height difference between the two reading frames and is independent of the instantaneous spacer tension $F$. Notably, this critical tension $F_t$ characterizes the local barrier for tRNA slippage, which is conceptually distinct from the macroscopic unfolding force of the downstream mRNA structure. Physically, $F_t$ depends sensitively on the characteristic length $x_b$. If the slippage involves a minimal local rearrangement ($x_b \sim 0.1$nm), $F_t$ reaches tens of pN; conversely, if the ribosome slides over a full stretched nucleotide ($x_b \sim 0.56$nm [11]), the required force drops to ~10pN. In practice, the exact $F_t$ for a given construct is extracted directly via global fitting to the experimental data.

FIG 3 illustrates the competition between the spacer tension $F$ and the critical tension $F_t$ in determining the conditional frameshifting probability $\phi_1$. A larger $F_t$ implies a higher intrinsic barrier that must be overcome to enter -1 frame, thereby suppressing frameshifting. Conversely, a stronger spacer tension $F$ lowers this effective barrier, facilitating the shift. The macroscopic efficiency therefore depends strictly on the dimensionless ratio $(F_t - F)/F_b$: it rises steeply when $F$ approaches $F_t$ and saturates only when $F \gg F_t$.

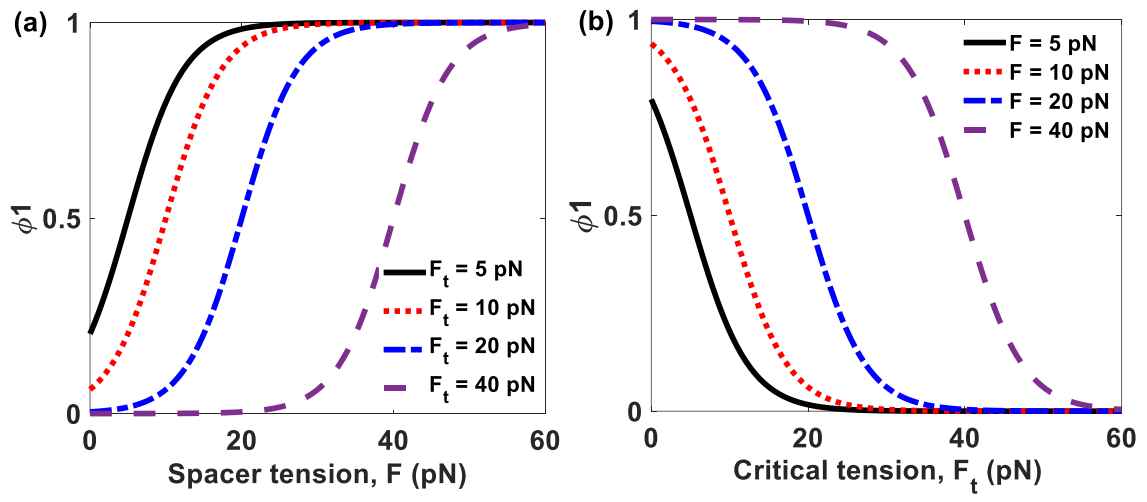

FIG 3. Conditional frameshifting probability $\phi_1$ as a function of (a) the spacer tension $F$ and (b) the critical tension $F_t$.

## C. Global frameshifting probability

The conditional frameshifting probability $\phi_1(F)$ applies only when the mRNA is in state 1. Since the mRNA can switch stochastically between states 0 and 1, the overall frameshifting probability must average over both states, weighted by probability that the mRNA occupies each state upon the ribosome reaching the frameshift site.

We first consider the slow-switching limit ($k_{\text{b}}, k_{\text{f}} \ll k_{\text{pass}}^{0}, k_{\text{pass}}^{1} + k_{\text{shift}}$). In this limit, the mRNA state remains essentially unchanged during the ribosome's dwell time. By solving the coupled master equations and averaging over the ribosome’s arrival time distribution (see SI Sec. S2), the global frameshifting probability simplifies to:

$$P_{\text{shift}}^{\text{slow}} = \pi_1 \phi_1(F) = \frac{1}{1+K} \cdot \frac{1}{1+e^{(F_{\text{t}}-F)/F_{\text{b}}}} \tag{9}$$

Here, $1/(1+K)$ reflects the steady-state probability of the frameshifting-competent state, and $\phi_1(F)$ describes the force-dependent efficiency.

However, Eq. (9) neglects the finite dwell time the ribosome spends at the frameshift site. During this time, the mRNA can undergo dynamic state switching, allowing the ribosome to dynamically gain or lose its frameshifting opportunity. Incorporating these first-order kinetic corrections (see SI Sec. S3), we obtain a closed-form expression for the global probability:

$$P_{\text{shift}} = \frac{R}{1+K} \cdot \frac{1}{1+e^{(F_{\text{t}}-F)/F_{\text{b}}}} \tag{10}$$

Where $R \equiv 1 - (\tau_{pass}^{1} - \tau_{pass}^{0})/\tau_1$ is the dimensionless kinetic correction factor. The physical meaning of $R$ is profound (see SI Sec. S5.1): At low-to-moderate forces, the longer dwell time in state 1 allows the mRNA to switch back to state 0, yielding $R < 1$ (a net loss of frameshifting opportunities). Conversely, at high forces, ribosomes stalling longer in state 0 gain a higher chance to switch into state 1, yielding $R > 1$ (a net kinetic gain). When the ribosome's dwell time is much shorter than the mRNA's residence time ($\tau_{pass} \ll \tau_1$), $R \rightarrow 1$ and the slow-switching limit is recovered.

From Eq. (10), it is evident that when $F_{\text{t}} - F \gg F_{\text{b}}$ (the moderate-force regime), the conditional probability simplifies to an exponential dependence, which recovers the empirical relation $\eta \sim \alpha e^{\beta F}$ derived by Cao and Chen [11] (see SI Sec. S5.3 for detailed derivation). However, this purely exponential relation has a fundamental physical flaw: it diverges unphysically and predicts efficiencies exceeding 100% at large forces. In contrast, our full expression Eq. (10) naturally provides a general and bounded fitting formula, $P_{\text{shift}} = A/[e^{(F_{\text{t}}-F)/F_b}]$ (where $A = R/(1+K)$ is the physical upper bound), which guarantees $P_{\text{shift}} < 1$ across the entire force range. As shown in Fig. S3, this bounded formula demonstrates excellent agreement with the experimental data while correctly predicting the saturation at high forces. Thus, Eq. (10) quantitively shows that the overall frameshifting efficiency is ultimately determined by the interplay between the mRNA conformational equilibrium, the dwell-time switching kinetics, and the mechanical force.

# III. RESULTS

## A. Monte Carlo validation

To rigorously validate the analytical theory, we performed Monte Carlo simulations of the full stochastic process for a range of spacer tensions $F$, critical tensions $F_{\text{t}}$, and equilibrium constant $K$. The first-order corrected theory shows excellent agreement with the simulations across the entire parameter space, confirming that our theoretical framework accurately captures the underlying stochastic kinetics. A detailed comparison and simulation parameters are provided in Sec. S4.

## B. Phase diagram of -1 frameshift probability

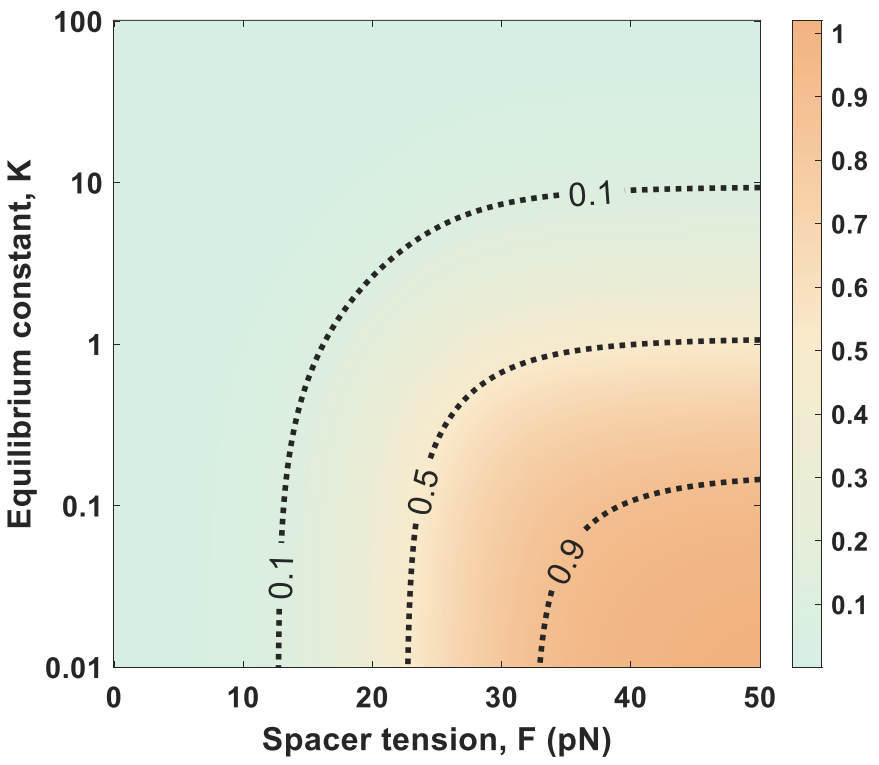

FIG 4. Phase diagram of $P_{\text{shift}}$ as a function of spacer tension $F$ and equilibrium constant $K$. Parameters: $\tau_{\text{pass}}^{0} = 50\text{s}, \tau_1 = 20\text{min}, F_{\text{t}} = 20\text{ pN}$. $x_{\text{b}} = 0.5\text{nm}$. $\tau_{\text{pass}}^{1}$ is calculated via Eq. (6).

Fig. 4 presents the phase diagram of $P_{\text{shift}}$ as a function of the spacer tension $F$ and the equilibrium constant $K$, with contour lines marking $P_{\text{shift}}$ = 0.1, 0.5, and 0.9. The diagram reveals that frameshifting efficiency depends strongly on both the mechanical force and mRNA conformational equilibrium. At large forces, the efficiency is primarily modulated by $K$: a large $K$ (mRNA predominantly in the non-frameshifting state) suppresses frameshifting even under strong tension. This explains why structurally similar pseudoknots with comparable unfolding forces can exhibit vastly different -1 PRF efficiencies: the difference lies not in the force itself, but the kinetics partitioning and equilibrium constant $K$. Conversely, when $K$ is small (i.e., the mRNA spends most of its time in the frameshifting-competent state), a sufficiently large spacer tension is still required to overcome the barrier for -1 slippage; otherwise, the overall efficiency remains low. Thus, the phase diagram illustrates the dual requirement for both mechanical force and conformational predisposition in achieving high frameshifting efficiency.

### C. Comparison with experiments

Chen et al. [12] and Zhong et al. [20] measured the unfolding forces of a series of variants derived from a single pseudoknot and found an exponential correlation between the average unfolding force and frameshifting efficiency (red stars and purple diamond respectively in Fig. 5a). In contrast, Ritchie et al. [13] measured structurally unrelated pseudoknots and found no significant correlation (blue circles in Fig. 5a). To expand the sample size and test this discrepancy, we compiled a broader set of experiments measuring various pseudoknots and hairpins [10, 12, 13, 15, 20-23] and plotted their average unfolding forces against frameshifting efficiencies in Fig. 5a. Evidently, no universal correlation exists across structurally distinct pseudoknots. We argue that this apparent paradox arises because the critical role of mRNA conformational switching and its couplings to mechanical forces are overlooked.

For a given pseudoknot family (e.g., the wild-type and its mutants), the structural and conformational differences are minimal, allowing us to assume that they share a roughly identical equilibrium constant $K$. As revealed by Eq. (10), $P_{\text{shift}}$ depends on the force (which can be approximated by the average unfolding force of the structure) via a universal S-shape distribution. For structurally different pseudoknots, however, $K$ varies significantly. This variation explains the scattered data points in Fig. 5a: efficiency is not determined by mechanical strength alone, but strongly modulated by the specific kinetic partitioning $K$. Notably, within the Ritchie dataset, we selected the homologous pair ScYLV WT and its mutant for direct fitting, while the $K$ values for the other structurally unrelated pseudoknots were predicted individually by mapping their data onto our theoretical S-curve (see Table S6). This raises an important question: if we can properly account for $K$ of each structural family, will the efficiency reveal a universal dependence on force?

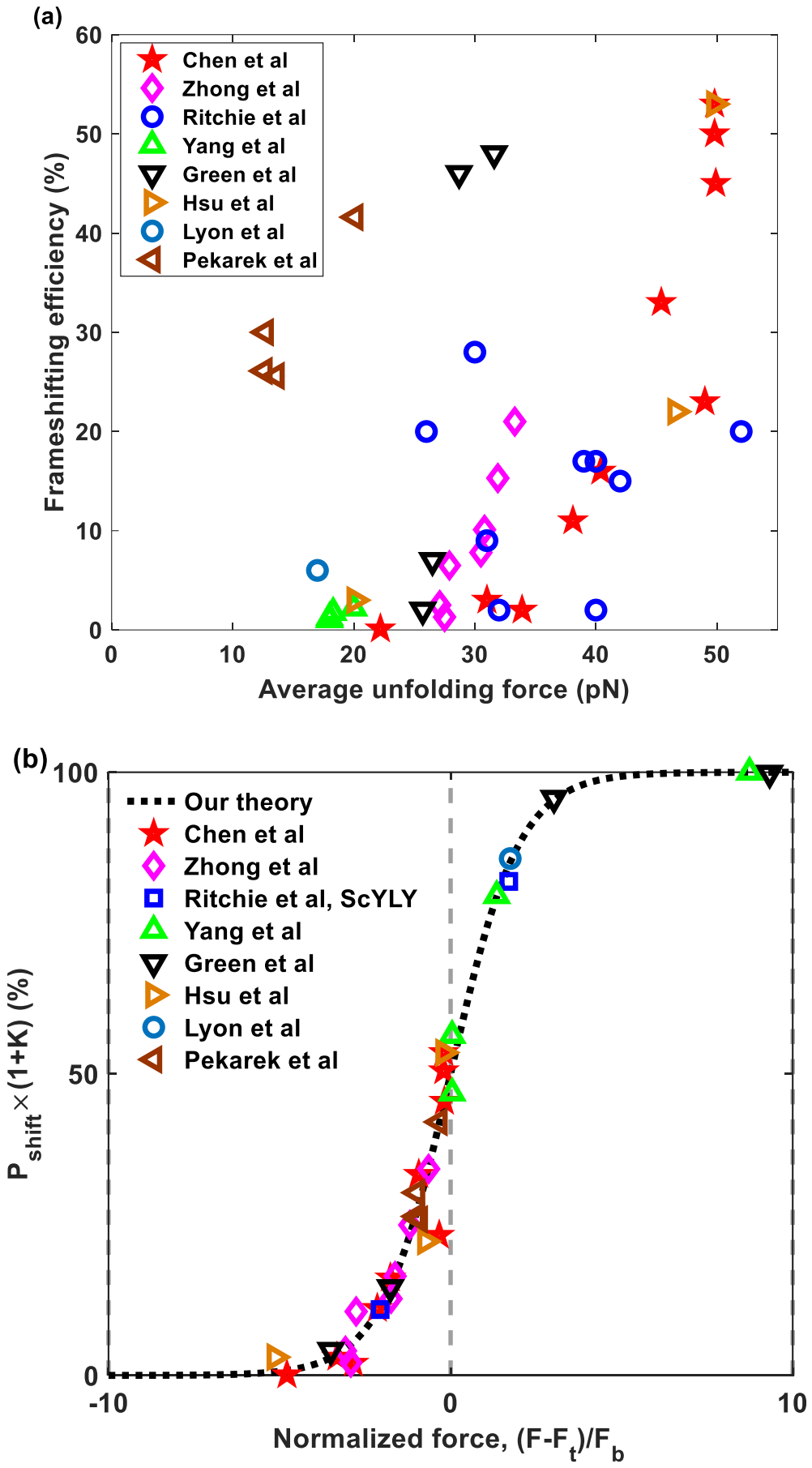

FIG 5. (a) Frameshifting efficiency vs. average unfolding force for experimental datasets. Despite the apparent exponential trends within homologous mutant families, no universal correlation exists across structurally distinct pseudoknots and hairpins. (b) The same comprehensive datasets are normalized and replotted against our theoretical prediction.

To answer this, we note that in most of these systems, the ribosome’s passage time is much shorter than the mRNA residence time ($\tau_{\text{pass}} \ll \tau_1$), rendering the kinetic correction factor $R \approx 1$. Therefore, we can use the slow-switching formula (Eq. (9)) to reliably fit each independent dataset and extract their respective $K$, $F_t$, and $F_b$ (see SI sec. S5.4). By plotting the normalized efficiency $P_{\text{shift}} \cdot (1+K)$ against the normalized force $(F-F_t)/F_b$, these seemingly disparate datasets remarkably collapse onto the universal curve predicted by our theory, as shown in Fig. 5b.

## IV. DISCUSSION AND CONCLUSIONS

In this work, we have developed a stochastic kinetic theory that couples mRNA conformational switching to the ribosome’s dynamics via the spacer tension $F$. The theory yields a closed-form expression for the global frameshifting probability, revealing that the efficiency is jointly governed by the equilibrium constant $K$ of mRNA conformational switching and the spacer tension $F$, rather than by mechanical stability of the downstream structure alone. This resolves the apparent contradiction that unfolding force correlates with frameshifting efficiency in some systems but not in others.

Here, we highlight that the mRNA conformational switching may involve local structural dynamics arising from the heterogeneity of the pseudoknot's refolding pathways, as evidenced by the alternate non-native conformations observed by Ritchie et al. [13] and the conformational entropy measured by Halma et al. [14]. Consequently, the equilibrium constant $K$ defined in Eq. (3) emerges as a critical but experimentally elusive parameter. Using our theory, we successfully extract the specific $K$ values for various structural families, and demonstrate that these previously disparate datasets elegantly collapse onto a universal curve (Fig. 5b). Future experiments that independently measure $K$, for example, through single-molecule FRET [15] or in vitro structural techniques like NMR [24] and BLI [25], would provide a critical test of our theory, potentially revealing systematic deviations that point to factors beyond the present framework.

To our knowledge, this is the first theory that couples the mechanical unfolding force of the downstream structure with the conformational switching equilibrium of the mRNA. The framework provides a unified quantitative basis for interpreting experimental data and for guiding future investigations on translational recoding. Furthermore, it offers a rational design principle for kinetic modulators, such as small molecules, antisense PNAs, or host factors, that suppress viral replication by altering the conformational switching equilibrium $K$ [5].

## ACKNOWLEDGMENTS

QZH and CX are supported by the Startup Grants 30804328 and 30804317 respectively from Minjiang University. GC is supported by Shenzhen Science and Technology Program (Shenzhen Natural Science Foundation in Basic Research General Program, JCYJ20240813113616021); National Natural Science Foundation of China grant (W2512022); Guangdong Basic Research Center of Excellence for Aggregate Science; and Shenzhen-Hong Kong Cooperation Zone for Technology and Innovation (HZQB-KCZYB-2020056).

[1] W. D. Penn et al., Annu. Rev. Virol. 7, 219 (2020).

[2] R. J. Riegger and N. Caliskan, Front. Mol. Biosci. 9, 842261 (2022).

[3] M. M. Zimmer et al., Nat. Commun. 12, 7193 (2021).

[4] K. Neupane et al., Nat. Commun. 12, 4749 (2021).

[5] R. Lu et al., Cell Rep. Phys. Sci. 7, 103589 (2026).

[6] C. Bao et al., eLife 9, e55799 (2020).

[7] M. B. M. Ramamonjiharisoa and S. Liu, Int. J. Mol. Sci. 26, 1294 (2025).

[8] D. P. Giedroc, C. A. Theimer, and P. L. Nixon, J. Mol. Biol. 298, 167 (2000).

[9] T. M. Hansen et al., Proc. Natl. Acad. Sci. U.S.A. 104, 5830 (2007).

[10] L. Green et al., J. Mol. Biol. 375, 511 (2008).

[11] S. Cao and S.-J. Chen, Phys. Biol. 5, 016002 (2008).

[12] G. Chen et al., Proc. Natl. Acad. Sci. U.S.A. 106, 12706 (2009).

[13] D. B. Ritchie, D. A. N. Foster, and M. T. Woodside, Proc. Natl. Acad. Sci. U.S.A. 109, 16167 (2012).

[14] M. T. J. Halma et al., Phys. Rev. Lett. 126, 038102 (2021).

[15] K. Lyon et al., Mol. Cell 75, 172 (2019).

[16] N. Caliskan et al., Mol. Cell 66, 558 (2017).

[17] P. Poulis et al., Nat. Commun. 13, 4231 (2022).

[18] N. Caliskan et al., Cell 157, 1619 (2014).

[19] E. Evans and K. Ritchie, Biophys. J. 72, 1541 (1997).

[20] Z. Zhong et al., Sci. Rep. 6, 39549 (2016).

[21] L. Yang et al., J. Am. Chem. Soc. 140, 8172 (2018).

[22] Y.-T. Hsu et al., Nucleic Acids Res. 49, 6941 (2021).

[23] L. Pekarek et al., Nucleic Acids Res. 51, 728 (2023).

[24] P. J. A. Michiels et al., J. Mol. Biol. 310, 1109 (2001).

[25] S. L. Wicks et al., Chem. Commun. 60, 13546 (2024).